\documentclass[submission,copyright,creativecommons]{eptcs}
\providecommand{\event}{ThEdu'25} 
\usepackage{iftex}

\ifpdf
  \usepackage{underscore}         
  \usepackage[T1]{fontenc}        
\else
  \usepackage{breakurl}           
\fi

\usepackage{enumitem}
\usepackage{graphicx} 
\usepackage{amsmath, amssymb}

\usepackage{hyperref}  

\usepackage[capitalize, nameinlink]{cleveref} 
\crefname{figure}{Figure}{Figures}
\crefrangeformat{figure}{#3Figures~#1#4--#5#2#6}

\usepackage{booktabs} 

\usepackage[]{mdframed} 
\newenvironment{proofframe}
{\begin{mdframed}[
    topline=false,
    leftline=true,
    bottomline=false,
    rightline=false,
    innertopmargin=2.5pt,
    innerbottommargin=1pt,
    innerleftmargin=10pt,
    outermargin=3pt,
    skipabove = 5pt,
    skipbelow = 0pt
    ]
}
{\end{mdframed}}

\title{Comparative Analysis of Student Proof Structure\\ following the use of Waterproof}
\author{Jelle Wemmenhove$^*$ \qquad Nick Hoofd \qquad Alexander Sch\"{u}ler-Meyer \qquad Jim Portegies
\institute{Eindhoven University of Technology\\ Eindhoven, The Netherlands}
\email{$^*$a.j.wemmenhove@tue.nl} 
}
\def\titlerunning{Analysis of Student Proof Structure after using Waterproof}
\def\authorrunning{Wemmenhove, Hoofd, Sch\"uler-Meyer, Portegies}
\begin{document}
\maketitle

\begin{abstract}
Waterproof is a proof assistant-based educational tool that is intended to help students with acquiring the skills of producing and writing mathematical proofs. This article analyzes the handwritten proofs by students who worked with Waterproof in terms of \emph{proof structure}, comparing them with the proofs of those who did not use the software. The notion of proof structure is operationalized by means of a coding scheme that combines the concepts of proof framework and logical deduction rules to label the individual steps in a proof according to their role in the structure. Students who used Waterproof were shown to more often introduce their variables and to more often signpost their proofs. The results also exposed that they were more likely to omit a specific logical step, which was addressed in a successive version of the tool thanks to this research. Overall, the results suggest that students become skilled in the particular type of behavior that gets trained with the educational software.
\end{abstract}

\section{Introduction} \label{sec:intro}

In order to help students acquire the skill of giving mathematical proofs, many teachers are turning to the use of proof assistants, see \cite{avigad2019course, leanpanel2021teaching, carl2022diprocheexperiments, kerjean2022frenchexperiments, iannone2024lean, iannone2025teachingwithlean} and survey \cite{tranminh2024survey}.
These tools have the potential to help students better understand how to compose and write proofs because they (1) give immediate feedback on the logical correctness of proof steps and (2)~provide a clear overview of the proof state---the available variables, premises, and intermediate results, as well as the proof's goals---at every stage of a proof.

Although there is important initial research on the effectiveness of the use of proof assistants in the classroom \cite{knobelsdorf2017coqprovingtasks, thoma2022abundantnumbers, bartzia2022apriori}, there is a growing need for this type of work \cite{hanna2024lean, martino2023review}. Proof assistants, for example, can be employed in many different ways, ranging from out-of-the-box usage to serving as the backend for custom-build educational tools. More questions remain: Which approaches provide the most educational benefit to students? What works well and what are the weak points? What kind of scaffolding is needed? 
Many experiments with proof assistants have also been performed in small groups with motivated students. How do these results generalize to regular courses with regular students? This article aims to contribute to this discussion by presenting research on the effects of using the educational software Waterproof in an introductory real analysis course.

\begin{figure}[ht]
    \setlength{\fboxsep}{0pt}
    \fbox{\includegraphics[width=454pt]{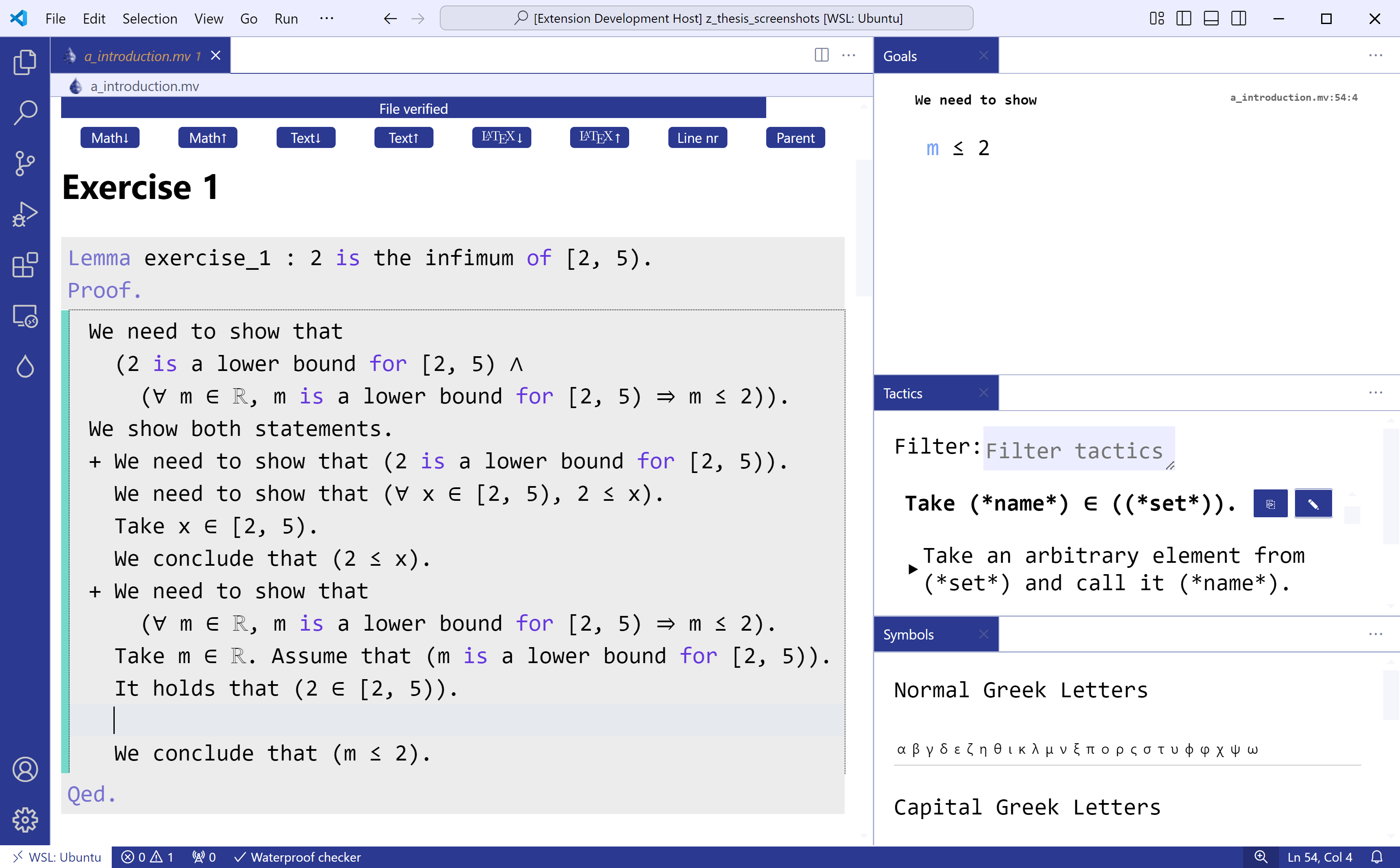}}
    \caption{Screenshot of the Waterproof software (version in use during this study). Students type out their proof in the outlined area on the left and receive feedback on proof correctness and proof structure. An overview of what statements still need to be proven is shown in the top-right. A side panel for inserting mathematical symbols (Greek letters in this case) is visible in the bottom-right.}
    \label{fig:screenshot}
\end{figure}

Waterproof \cite{wemmenhove2024waterproof} is an educational tool built on top of the \textsc{Rocq} proof assistant. It implements a custom, approachable editor for the proof assistant and a custom proof writing language that allows students to construct a proof sentence-by-sentence using steps that are also used in conventional mathematical proofs.
The system is part of a larger trend of proof assistants being adapted into dedicated educational tools, with systems like \textsc{Verbose Lean} \cite{massot2024leanverbose}, \textsc{ProofBuddy} \cite{karsten2023proofbuddy}, and \textsc{d$\exists\forall$duction} \cite{deaduction2020repo} all aiming to improve the teaching of mathematical proof production, with the final goal being that students are able to write good quality proofs by hand, i.e., without computer assistance.
The transfer of proof writing skills from proof assistants to pen-and-paper methods, however, is not automatic \cite{knobelsdorf2017coqprovingtasks, leanpanel2021teaching, iannone2025teachingwithlean}. Both Waterproof and \textsc{Verbose Lean} explicitly aim to address this issue by utilizing a custom proof writing language that is designed to resemble the style of handwritten proofs.
The Waterproof system has been in development since 2019 and has primarily been used to support teaching in the Analysis~1 course ($\sim 200$~students) at the Eindhoven University of Technology. Use of the tool for students was voluntary in academic years 2019/2020--2023/2024 and became compulsory in 2024/2025.

This article compares the handwritten proofs of students who used Waterproof in the Analysis~1 course with those of students who did not use the tool by taking an in-depth look at their \emph{proof structure}.
Specifically, we analyze how well students' proofs adhere to the explicit inclusion of certain proof steps as expected based on the rules of logic and the conventions in the course.
Like in the work by Thoma and Iannone \cite{thoma2022abundantnumbers} who examined the effects of using the out-of-the-box proof assistant \textsc{Lean} on students' proof writing, the analysis is carried out by labeling individual steps in a student's proof, but with a custom coding scheme.

A proof’s structure is largely determined by the logical structure of the statement that is to be shown. This results in a global outline for the proof, called the \emph{proof framework} \cite{selden1995proofframework, selden2018proofframeworkstarted}. Individual steps in the outline can be linked to \emph{introduction rules} in formal logic, which, together with their dual of \emph{elimination rules}, provide a fine-grained classification for steps of a logical nature. Which of these steps are required to be explicitly included in a proof also depends on the conventions in a course. In Analysis~1, for example, students are taught to explicitly write out the step for obtaining a variable from an $\exists$-statement. Although some mathematicians may find this step superfluous, it was adopted in the course because skipping this step can easily lead to logical mistakes for novices, as described by Epp \cite{epp2009issuesexistential}.

The notions of proof framework, formal logical rules, and the course's conventions are combined into a single coding scheme for labeling individual proof steps according to their role in a proof's structure. This scheme is then used to quantitatively compare the proofs of Waterproof and non-Waterproof students in two studies. The first, Study~I, analyzes the different frequencies with which certain proof steps are used in the students' proofs. These frequencies are compared between the two student groups as well as against the counts of proof steps from a standard solution. In the second, Study~II, proofs from the two student groups are contrasted based on their number of \emph{missing} proof steps, steps which ought to have been included according to the internal logic of the individual proof and the course's conventions. The differences observed between the two student groups in both studies are then also linked to characteristics of the way of proof writing in the Waterproof software.

The research was performed in the context of the Analysis~1 course in academic year 2023/2024 when the use of Waterproof was still voluntary. To not interfere too much with the regular teaching of the course, students were allowed to self-select for participation in the study, but this also meant that students could determine for themselves whether and how much to use the Waterproof tool. As a result, it was observed that Waterproof was mainly used by a lower-performing cohort of students, perhaps because they saw they tool as a potential way to help them pass this difficult course.
This bias prevents conclusions to be drawn about Waterproof's effect on student learning. 

After the analysis of the results in this study, the Waterproof software was updated to reflect the new insights. A few of the technical aspects of these changes have been presented at the ThEdu'24 conference last year, especially surrounding the desired behavior of quantifiers and subsets. Whereas several different directions were discussed, in the end another approach was taken and implemented in the Waterproof library. Some observations about the effects of these changes are shared in the \emph{\nameref{sec:discussion}}.

\section{Related work} \label{sec:relatedwork}

Along with the numerous accounts of teachers that have started using proof assistants in their mathematics education \cite{avigad2019course, leanpanel2021teaching, carl2022diprocheexperiments, kerjean2022frenchexperiments, iannone2024lean, iannone2025teachingwithlean, tranminh2024survey}, there has been an increase of investigations into these systems undertaken by experts in educational research.

To examine the potential effects of different proof assistants and proof assistants-based tools, Bartzia, Meyer, and Narboux \cite{bartzia2022apriori} performed an \emph{a priori} analysis of five different systems. They examined how the teaching and learning of proof could potentially be impacted by the characteristics of each system, namely their language and interaction mode, their automation and user assistance level, and their visualization of the proof structure and the proof state. They warn that proof assistants may provide too much assistance for certain tasks, like memorization of definitions and theorems, and that, by their local presentation of the proof state, they discourage students from reflecting on the global argument of the proof.

Knobelsdorf et al.~\cite{knobelsdorf2017coqprovingtasks} examined the usefulness of \textsc{Rocq} for teaching mathematical proof production by testing it in a small course for undergraduate Computer Science students. They found that with clearer formulations for the tactics of basic proof steps, students managed well to work with \textsc{Rocq}. Students benefited from its immediate feedback and scaffolding, whilst not being limited by the strictness of its formality. Student performance on the exam questions, which mixed \textsc{Rocq} proofs with pen-and-paper proofs, did however decrease as proving tasks moved away from formal \textsc{Rocq} proofs. As potential causes, the authors mention the role of situated cognition and that there may not have been enough attention in the course design for dismantling the proof assistant's support. 
Such explicit de-scaffolding was taken up in a follow-up project by the coauthors B\"ohne and Kreitz \cite{bohne2018didacticalmehtod}.

Thoma and Iannone \cite{thoma2022abundantnumbers} performed an in-depth, qualitative analysis of handwritten proofs produced by students who had worked with the \textsc{Lean} proof assistant. \textsc{Lean} was introduced to these students during extra-curricular workshops as part of an intro-to-proofs course. 
Based on the written proofs and interviews during the proof production process, the authors labeled student actions associated with successful proof comprehension and writing according to Fukawa-Connelly \cite{fukawaconnelly2012succesfulproofcharacteristics}. Before comparison with proofs from their non-\textsc{Lean} peers, the proofs from both groups were matched to have a similar score of overall validity and completeness (adapted from Zazkis et al.~\cite{zazkis2015proofscore}). The authors found that the students who had engaged with \textsc{Lean} were more accurate and correct in their use of mathematical language and symbols. Their proofs also contained full sentences including punctuation marks. Furthermore, students who had used \textsc{Lean} showed a clearer understanding of what statements were to be shown and how to break up these proof goals into further subgoals.

In \cite{iannone2025teachingwithlean}, Iannone, Marasingha, and Thoma provide an accessible overview of their research into the use of proof assistants in proof education. Specifically, they mention the study \cite{thoma2022abundantnumbers} above and an ongoing investigation into the different ways that students interact with such tools and with pen-and-paper thinking simultaneously. They describe the fruitful collaboration they have had with mathematics teachers, and that the two-sided interest gives hope for the educational research to lead to lasting innovations.

\section{Theoretical background} \label{sec:background}

To operationalize the notion of proof structure, this study draws on the concept of a proof framework and on the ideas of introduction and elimination rules from formal logic. 

The order of logical symbols in a mathematical statement requires certain proof steps to be performed in a specific sequence. These form a skeleton for the proof that is called the \emph{proof framework} \cite{selden1995proofframework, selden2018proofframeworkstarted}. This framework does not depend on any of the creative decision making aspects involved in proof production and can be written out almost automatically. To initiate a $\forall$-proof, for example, one starts with a step of the form “Let $x \in X$ .”, and these steps indeed belong to the proof framework. A full example of a framework is presented in \cref{fig:proofframework}. It shows how the framework is developed in stages by iteratively expanding definitions in the proof goal. The concept of a proof framework was originally developed by Selden and Selden \cite{selden1995proofframework} to describe students’ difficulty with being able to assess whether a certain proof structure proves a given statement. Since then, they have incorporated proof frameworks into their introduction-to-proof course as a method for students to get started with a proof, emphasizing the iterative development of the proof framework, see Selden, Selden, and Benkhalti \cite{selden2018proofframeworkstarted}.

Many of the individual steps in a proof that make up its structure can be characterized by linking them to the notion of \emph{introduction} and \emph{elimination rules} from formal logic. In a logical system, introduction rules specify how statements starting with a logical symbol (e.g.,\,$\forall, \exists, \Rightarrow, \wedge, \vee$) can be derived from earlier statements. Their duals, elimination rules, specify how such statements can be used to derive new statements. Similarly in everyday mathematics, the logical symbol heading a statement governs which steps can be used to start a proof of that statement and how such a statement can be used. These steps can thus be labeled as introduction and elimination steps for their respective logical symbol. \cref{tab:introelimsteps} shows a list of examples of introduction and elimination proof steps for each logical operator. Only the introduction steps are found in a proof framework: when and if certain premises are to be used---the steps corresponding to elimination rules---cannot be determined a priori.

\begin{figure}[ht]
    \centering
    \begin{minipage}{0.85\linewidth}
    \begin{mdframed}
        \textbf{Exercise.}\quad Prove that for all points $a \in \mathbb{R}$ and for all functions $f,g:\mathbb{R} \to \mathbb{R}$ continuous at $a$\,, the sum $f + g$ is continuous at $a$\,.
    \end{mdframed}
    \end{minipage}\\
    ~\\[1pt]
    ~\\
    \begin{minipage}{0.85\linewidth}
    \begin{mdframed}
        \textbf{Proof.} (First-level framework)
        \begin{proofframe}
            Let $a \in \mathbb{R}$ and let $f, g : \mathbb{R} \to \mathbb{R}$ be continuous at $a$\,.\\
            $\hdots$\\
            Therefore $f+g$ is continuous at $a$\,.
        \end{proofframe}
    \end{mdframed}
    \begin{mdframed}
        \textbf{Proof.} (Second-level framework)
        \begin{proofframe}
            Let $a \in \mathbb{R}$ and let $f, g : \mathbb{R} \to \mathbb{R}$ be continuous at a.
            \begin{proofframe}
                To show: ~~$\forall\,\varepsilon > 0,\,\exists\,\delta > 0,\,\forall\, x \in \mathbb{R},$
        \begin{center}
            \quad\quad $0 < | x - a | < \delta \implies | (f+g)(x) - (f+g)(a) | < \varepsilon$\,.
        \end{center}
                Let $\varepsilon > 0$\,.\\
                $\hdots$\\
                Choose $\delta := \hdots$~.\, Note that $\delta > 0$\,.\\
                Let $x \in \mathbb{R}$\,.\\
                Assume that $0 < |x-a| < \delta$\,.\\
                $\hdots$\\
                Thus $| (f+g)(x) - (f+g)(a) | < \varepsilon$\,.
            \end{proofframe}
            Therefore $f+g$ is continuous at $a$\,.
        \end{proofframe}
    \end{mdframed}
    \end{minipage}
    \caption{Example of an iteratively expanded proof framework. Adapted from Selden and Selden \cite{selden2010formalproblem}. The ``To show:~$\hdots$''-step was added to make explicit the unfolding of the definition of continuity in the conclusion.}
    \label{fig:proofframework}
\end{figure}

\begin{table}[ht]
    \centering
    \begin{tabular}{ccll}
    \toprule
         Statement ($\star$) && Introduction step & Elimination step \\
    \midrule
        $\forall\, x \in X,\, P(x)$ && Let $x \in X$\,. & Use $x := a$ in ($\star$)\,. \\ \addlinespace[3pt]
        $\exists\, x \in X,\, P(x)$ && Choose $x := a$\,. & Obtain $x$ according to ($\star$). \\ \addlinespace[3pt]
        $A \Rightarrow B$ && Assume that $A$\,. & \textit{(modus ponens)} \\ \addlinespace[3pt]
        $A \wedge B$ && We show both $A$ and $B$\,.~ & By ($\star$) it holds that $A$\,. \\
        && \,\textbullet\, Proof $A$\,: ... & \,/\, By ($\star$) it holds that $B$\,. \\
        && \,\textbullet\, Proof $B$\,: ... & \\ \addlinespace[3pt]
        $A \vee B$ && We claim that $A$\,. & By ($\star$) either $A$ or $B$\,. \\
        && \,/\, It suffices to show $B$\,. & \,\textbullet\, Case $A$\,: ... \\
        && & \,\textbullet\, Case $B$\,: ... \\
    \bottomrule
    \end{tabular}
    \caption{Examples of proof steps for the proving (introduction) and the utilization (elimination) of statements headed by quantifiers and logical operators.}
    \label{tab:introelimsteps}
\end{table}

\clearpage

On a technical level, the correspondence between everyday proof steps and formal introduction and elimination rules is not necessarily straightforward. For instance, the inputs and outputs of the formal rules in a logical inference system may not represent proof states directly, such as in Gentzen’s natural deduction system \cite{gentzen1935naturaldeduction1, gentzen1935naturaldeduction2}. This is also not the goal of such formal systems. The aim of their design is to obtain nice meta-theoretical properties, like being able to make due with as small a number of inference rules as possible. This can be at odds with studies like this one, where we would like to have a broad categorization to distinguish between subtly different proof steps. Nonetheless, the precise formulation of logical rules in these formal systems is useful for analyzing student proofs. Durand-Guerrier and Arsac \cite{durandguerrier2005issuesae}, for example, used Copi’s natural deduction system \cite{copi1954naturaldeduction} to analyze students' mistakes with using $\exists\,\forall$-quantifiers in the right order.

Besides steps that correspond to introduction and elimination rules, there are also other steps that contribute to the structure of a proof. \emph{Signposting} steps, like “To show:~$\dots$” and “Therefore $f + g$ is continuous at $a\,$.” in the proof framework in \cref{fig:proofframework}, help to communicate the proof's structure to the reader. Other steps which could in principle be characterized using formal logical rules are better described with their own categories. The use of theorems and lemmas, for example, could be considered as one big application of modus ponens and $\forall$-elimination, but this would only obscure the actual meaningful structure of the proof. Similarly, it is useful to highlight the unfolding of definitions with a label of its own. The same goes for the special, logically-mandatory “Note that $\delta > 0\,$.”-step in the proof framework in \cref{fig:proofframework}. Although this check could be subsumed by a more general, logical step, it serves a distinct purpose which is reflected in its distinct linguistic formulation. In this study, this step is correspondingly given its own marker as well.

The above description of the different kinds of steps found in a proof framework and the notions of introduction and elimination steps were developed into a coding scheme to label individual proof steps based on their role in a proof’s structure. The full schema is listed in \cref{tab:coding} in the \emph{\nameref{sec:method}} section below.

\section{Course context} \label{sec:course}

This study examines the effect of Waterproof on students in the Analysis~1 course at Eindhoven University of Technology (TU/e). For the past six years, (academic years 2019/2020 -- 2024/2025) the software has been used to support the teaching of mathematical proof writing in this course.

The objective of the Analysis~1 course is to teach students the basics of real analysis, i.e., how to prove the theorems from calculus in a rigorous way using $\varepsilon$,$\delta$-definitions. It is a mandatory course for all first-year mathematics undergraduate students at TU/e. The course covers mathematical content such as metric spaces, sequences, series, convergence, limits, and continuity, but it also aims to teach students how to write  mathematical proofs in itself. Proofs and logic are already introduced to students during an earlier course in the curriculum, but students' proof writing skills are often still in development at this point in their education.

Approximately 200 students register for the course each year. Most are first-year students, some are taking the course for a second time. Almost all students are mathematics majors for whom the course is a mandatory part of the curriculum. Some math students are enrolled in a combined program with either physics or computer science as a second major.

The course lasts for eight weeks and has a study load of 5 ECTS. This load includes lectures, instruction sessions, homework, a midterm, and a final exam. Lectures are given twice a week in two-hour blocks. Each lecture block is preceded by a two-hour block of instruction sessions. For the instruction sessions, students are spread over a number of classes, each led by a different instructor.

In instruction classes where the teachers can offer support for Waterproof, students can complete some of their homework exercises using the program. The exercises that are available in Waterproof are the ones that focus strongly on the mechanical aspects of proving. Students are informed ahead of time in which instruction classes they are be able to use the tool.

Besides through the use of Waterproof, proof writing is also given special attention in the rest of the course. The lecture notes\footnote{Available at \url{https://jwporteg.win.tue.nl/Analysis-Notes.pdf}.} contain an appendix on “Best practices” for proof writing. For example, it explains and provides example formulations for the introduction and elimination steps from the previous section. To reinforce the relationship between the best practices and the course’s mathematical content, the best practices are also referenced during the lectures.

\section{Method} \label{sec:method}

Written solutions to a question from the Analysis~1 exam were used to compare students' proofs in terms of proof structure.
Individual steps in these proofs were labeled according to their role in the structure using the custom coding scheme described below. The same coding scheme was also used to identify missing proof steps in students' proofs. Student proofs were compared in terms of the frequencies of proof steps that were used, both between the two groups and against a standard solution (Study~I), and in terms of the frequencies of proof steps that were missing (Study~II). The full study was approved by the ethical research board and informed consent was obtained from all participants.

\subsection{Participants}

\begin{figure}[ht]
    \centering
    \includegraphics{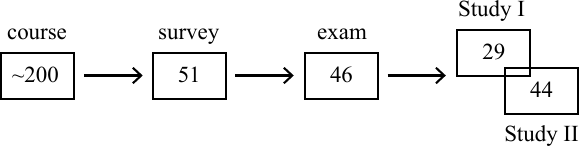}
    \caption{Breakdown of students numbers involved in the research.}
    \label{fig:studentnrs}
\end{figure}

All students in the course were invited to participate ($\sim 200$ students). Students were first asked to fill out a survey about their study background and their use of Waterproof during the course. The survey also included a form to give consent for participation in the study. 51 students completed the questionnaire and consented to the analysis of their exam solutions, 46 of which actually took the final exam. After being filtered for suitability for analysis, the proofs from their exam solutions were used in Study I (29~student proofs) and Study II (44 student proofs). A breakdown of student numbers is also shown in Figure \ref{fig:studentnrs}.

In order not to interfere with the regular teaching of the Analysis~1 course, students were left to decide for themselves whether and how often they wanted to use the Waterproof tool. This self-selection of students in Waterproof and non-Waterproof users resulted in an observed bias of Waterproof being mainly used by a lower-performing cohort of students that had scored lower grades on relevant prior courses. A full analysis of students' backgrounds is given in \cref{sec:results:survey}. It was not observed that Waterproof was mainly used by Computer Science students; it is sometimes thought that these tools may appeal to such students in particular because using a proof assistant feels similar to coding.

\subsection{Materials}

\subsubsection*{Student survey}
The survey started with some general questions to better understand which students participated in the study. Specifically, students were asked what their study program was and whether this was the first time that they had taken the course or if they were retaking it. Next, students were asked to share their grades from two relevant prior courses, namely the university-wide calculus course and a specific course on set theory and logic that introduced students to mathematical proof writing. Finally, students were asked how many Waterproof exercise sheets they had worked on during the course, ranging from 0 to~11. The results of the survey showed a clear drop off in student numbers beyond two exercise sheets, so students who had worked on $\geq 3$ exercise sheets were categorized as Waterproof (WP) students and the others as non-Waterproof (non-WP) students.

\subsubsection*{Coding scheme for proof structure}
The coding scheme that was used for labeling proof steps and identifying missing ones is shown in \cref{tab:coding}.
An example of a fully coded proof is given for the standard solution to the exam exercise, see the section below, in \cref{fig:standardsolution}.
As detailed in \cref{sec:background} above, it assigns labels to individual proof steps based on their role in a proof's structure. 
Note that the scheme does not include labels for proving or utilizing conjunctions ($\wedge$-\textsc{intro} and $\wedge$-\textsc{elim}), proving disjunctions ($\vee$-\textsc{intro}), or utilizing implications ($\Rightarrow$-\textsc{elim}, i.e., modus ponens), since these steps are usually performed implicitly in mathematics. The marker for the utilization of $\forall$-statements ($\forall$-\textsc{elim}) is only used for explicit usage of such statements, not for labeling deductive reasoning steps that hold for general variables of some type.

The fourth column in \cref{tab:coding} shows which proof steps were included in the counting of missing steps in the analysis of student proofs in Study~II. These steps were considered mandatory in the course, meaning that students were expected to write out these steps explicitly.
For other steps, such as signposting or the explicit use of theorems, students were told to include these whenever they were needed to keep the proof readable and understandable, but this inclusion could not be made mandatory precisely because there are no hard rules for exactly when these steps are required in handwritten proofs. With the use of theorems, for instance, it can be better to only explicitly mention the key theorems that are used in a proof instead of providing full justifications for every claim (as is done in formal math proofs written in proof assistants).

\begin{table}[ht]
  \centering
 \begin{tabular}{lllc}
    \toprule
        Code & Description & Example proof step & Mandatory \\
    \midrule
        $\forall$-\textsc{intro}        & Start proof $\forall$-statement & Let $x \in X$\,. & \checkmark\\ \addlinespace[2pt]
        $\exists$-\textsc{intro}        & Start proof $\exists$-statement & Choose $x := a$\,.& \checkmark \\ \addlinespace[2pt]
        $\Rightarrow$-\textsc{intro}    & Start proof implication & Assume that $A$\,.& \checkmark \\ \addlinespace[2pt]
        $\forall$-\textsc{elim}         & Use $\forall$-statement & Use $x := a$ in ($\star$)\,.& \checkmark \\ \addlinespace[2pt]
        $\exists$-\textsc{elim}         & Use $\exists$-statement & Obtain $x$ according to ($\star$)\,.& \checkmark \\ \addlinespace[2pt]
        $\vee$-\textsc{elim}            & Start case distinction & By ($\star$) either $A$ or $B$\,.& \checkmark \\ \addlinespace[2pt]
    \midrule
        \textsc{domain check}            & Check condition quantifier & Note that $\delta > 0$\,.~~/~~ Indeed $a \in D$\,.& \checkmark \\ \addlinespace[2pt]

        \textsc{unfold def} & Unfold definition & By definition of $\hdots$ it holds that $\hdots$ &\\ \addlinespace[2pt]
        \textsc{use thm}    & Use theorem or lemma & By the $\hdots$ theorem it holds that $\hdots$&\\ \addlinespace[2pt]
        \textsc{signpost (case)}        & Indicate start specific case & Case $A$\,: & \checkmark \\ \addlinespace[2pt]
        \textsc{signpost (goal)}         & Indicate proof goal & We need to show that $\hdots$&\\ \addlinespace[2pt]

        \textsc{signpost (concl)}        & Repeat larger conclusion & Thus, we have shown that $\hdots$&\\
    \bottomrule
  \end{tabular}
  \caption{Coding scheme for labeling individual proof steps according to their role in the proof structure and whether the inclusion of these steps was mandatory. \underline{Clarification 1:} $\forall$-\textsc{elim} is only used for labeling explicit usage of $\forall$-statements. \underline{Clarification 2:} \textsc{domain check} is only used for labeling steps that check that a specified variable indeed satisfies an additional constraint placed on it by its \emph{quantification}, such as the condition that $\delta > 0$ in the statement ``$\exists\,\delta > 0\,,\,...$''. It is not used for general claims of subset membership, like the unlabeled claim $k \in \mathbb{N}$ at the end of the proof in \cref{fig:standardsolution}.}
  \label{tab:coding}
\end{table}

\subsubsection*{Exam exercise and standard solution}

\cref{fig:standardsolution} shows the exam exercise as well as the (coded) standard solution against which students' proofs were compared in Study~I. This standard solution served as an example in the grading guidelines of the exam on how to attribute points to the student solutions. It followed the approach that most students were expected to take, namely the one that was taught during the course for solving these kinds of exercises. \cref{fig:standardsolution} also demonstrates the coding procedure: the proof has been separated into individual steps and these have been assigned labels according to the scheme in \cref{tab:coding}. Not all steps have been assigned a code and some steps have been assigned multiple. 
Due to its correctness, this solution can unfortunately not be used to showcase the identification of missing steps.

\begin{figure}[ht]
    \centering
    \begin{minipage}{0.7\linewidth}
    \begin{mdframed}
        \textbf{Exercise final exam.}\quad Consider the subset $A \subset \mathbb{R}$ given by
        \[
            A := \{a \in \mathbb{R} \mid \exists\,\ell \in \mathbb{N} \text{ such that } 10^\ell \cdot a \in \mathbb{N}\setminus \{0\}\}~.
        \] Determine $\inf A$ and prove your answer.
    \end{mdframed}
    \end{minipage}\\
    ~\\[1pt]
    ~\\
    \begin{minipage}{0.84\linewidth}
    \begin{mdframed}
        \textbf{Standard solution.}\\[8pt]
        \begin{tabular}{lcc}
            Proof step && Code \\
        \midrule
        \midrule
            We claim that $\inf A = 0$\,. && - \\ \addlinespace[2pt]
            By  alternative characterization of the infimum,\quad &&  \textsc{use thm}  \\ \addlinespace[2pt]
            it suffices to show that && \textsc{signpost (goal)} \\
            \quad \phantom{i}(i) 0 is a lower bound for $A$\,; &&  \\
            \quad (ii) $\forall\, \varepsilon > 0\,, \exists\, a \in A\,,~a < 0 + \varepsilon$\,. && \\ \addlinespace[2pt]
        \midrule
            For (i), && - \\ \addlinespace[2pt]
            we need to show that $\forall\,a\in A\,,~0 \leq a$\,. && \textsc{signpost (goal)}; \\
                && \textsc{unfold def} \\ \addlinespace[2pt]
            Let $a \in A$\,. && $\forall$-\textsc{intro} \\ \addlinespace[2pt]
            Then $\exists\,\ell \in \mathbb{N}, 10^\ell \cdot a \in \mathbb{N} \setminus \{0\}$\,. && \textsc{unfold def} \\ \addlinespace[2pt]
            Obtain such an $\ell \in \mathbb{N}$\,. && $\exists$-\textsc{elim} \\ \addlinespace[2pt]
            Then $10^\ell \cdot a \geq 0$ and since $10^\ell > 0$ also $a \geq 0$\,. && - \\ \addlinespace[2pt]
        \midrule
            For (ii), && - \\ \addlinespace[2pt]
            we need to show that && \textsc{signpost (goal)} \\ 
            \quad~~ $\forall\, \varepsilon > 0\,, \exists\, a \in A\,,~a < 0 + \varepsilon$\,. && \\ \addlinespace[2pt]
            Let $\varepsilon > 0$\,. && $\forall$-\textsc{intro} \\ \addlinespace[2pt]
            Define $k := \mathsf{max}(\lceil -\log_{10}\varepsilon \rceil + 1, \,0)$\,. && - \\ \addlinespace[2pt]
            Then $k \in \mathbb{N}$ and $k > -\log_{10}\varepsilon$\,. && - \\ \addlinespace[2pt]
            Choose $a := 10^{-k}$\,. && $\exists$-\textsc{intro} \\ \addlinespace[2pt]
            Note that $a \in A$\, && \textsc{domain check} \\ \addlinespace[2pt]
            and $a = 10^{-k} < 10^{-(-\log_{10}\varepsilon)} = \varepsilon$\,. && - \\ \addlinespace[2pt]
        \midrule
            Therefore $\inf A = 0$\,.    && \textsc{signpost (concl)}
        \end{tabular}
    \end{mdframed}
    \end{minipage}
    \caption{Exercise from the final exam (top) and the standard solution (bottom) which has been separated into individual proof steps and coded according to the scheme in \cref{tab:coding}. The standard solution does not contain any $\Rightarrow$-\textsc{intro}, $\forall$-\textsc{elim}, $\vee$-\textsc{elim}, or \textsc{signpost (case)} proof steps.}
    \label{fig:standardsolution}
\end{figure}

\subsection{Procedure}
An invitation to fill out the survey and the consent form was sent out to all students before the final exam. Students who had not taken the exam were filtered out afterwards.

Students' proofs were coded by transcribing their texts and separating these out into their individual steps. These steps were then labeled according to the coding scheme in \cref{tab:coding}. During this process, missing steps of the kinds as specified in \cref{tab:coding} were identified and inserted in-between the student's original lines. This sometimes required a careful reading of the student proof to determine what their argument actually was and thus what steps it would require to correct the proof's structure.
The students' proofs were coded separately by two of the research members, who then together with a third member discussed differences and came to an agreement on the final coding.
During the coding, it was also recorded which proofs were suitable for comparison in Study~I and Study~II.

For Study~I, it was important that it made sense to compare counts of present proof steps between different student proofs and the standard solution. Therefore it was decided to only compare student proofs which followed the same approach as the standard solution. This excluded proofs by contradiction and proofs that relied on case distinctions. Two proofs which were incomplete were excluded on the same grounds. In total this left 29 student proofs for the comparison in Study~I.

Study~II was to compare the counts of missing proof steps according to a proof's internal logic, so it was only required that student proofs were coherent enough to identify missing steps. This naturally excluded the incomplete proofs, since for these it was unclear what the student's intended argument would have been. Besides the two incomplete solutions, missing steps could indeed be identified for all remaining 44 proofs.

\clearpage 

\section{Results} \label{sec:results}

\subsection{Students' background} \label{sec:results:survey}

The majority of students, 36 out of 46, were from the Applied Mathematics program.
11~of these were double major students, combining mathematics with Computer Science or Applied Physics.
Almost all students, 41 out of 46, took the course for the first time.
Out of these 46 students, 20 had used Waterproof during the course whilst 26 had not.

\begin{figure}[ht]
    \centering
    \includegraphics[height=4.6cm]{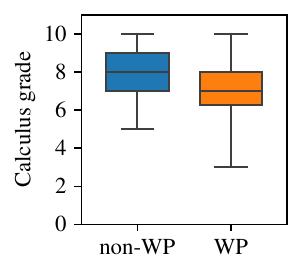}
    \quad
    \includegraphics[height=4.6cm]{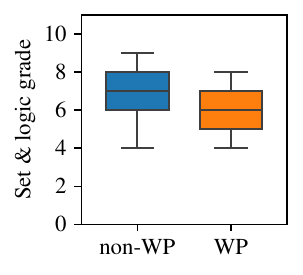}
    \\[5pt]
    \includegraphics[height=4.6cm]{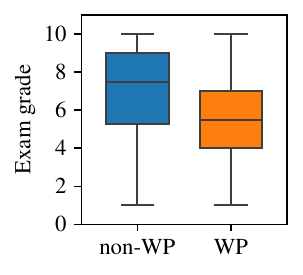}
    \quad~
    \includegraphics[height=4.6cm]{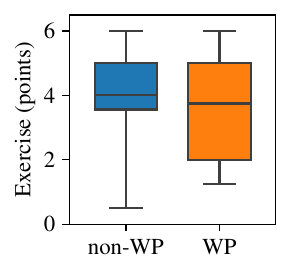}
    \caption{Difference in performance between non-Waterproof (non-WP) and Waterproof (WP) students. Higher scores indicate a better performance.}
    \label{fig:studentscores}
\end{figure}

Waterproof was used by a lower-performing cohort of students.
\cref{fig:studentscores} shows both student groups' grades for the two preceding courses, the course exam itself, and their score on the exam exercise analyzed in this study.
The exams were graded on a 0--10 scale and the exercise was graded on a 0--6 point scale.
For both prior courses, the non-Waterproof students' median score was one point higher than that of the Waterproof students (7.0 vs.~6.0 for set theory and logic; 8.0 vs.~7.0 for calculus).
For the course exam, the non-Waterproof students even scored two points higher in the median (7.5 vs.~5.5).
On the specific exercise considered in this study, non-Waterproof students scored relatively poorly, whereas the Waterproof students performed relatively well: in the median 4 points vs.~3.75 points ($\approx$ 6.67 vs.~6.25 when scaled to a 0--10~point range). The distribution of the Waterproof students' points did show a heavier tail towards the lower scores.

It is sometimes thought that proof assistants, with their similarity to coding, may appeal primarily to Computer Science students. This was not observed in this study. Out of the 11 participants who studied Computer Science, including 7 double majors with Applied Mathematics, only 4 students used Waterproof, a smaller ratio (36.3\%) than seen with participants as whole (43.5\%).

\subsection{Study~I: frequency of proof steps}

\begin{table}[ht]
  \centering
 \begin{tabular}{lccc}
    \toprule
        Proof step & Non-Waterproof students & Waterproof students & Standard\\
                   & ($N = 15$)           & ($N = 14$) & solution \\
    \midrule
        $\forall$-\textsc{intro}        & 1.80 & 1.64 & 2 \\ \addlinespace[2pt]
        $\exists$-\textsc{intro}        & 1.13 & 1.35 & 1 \\ \addlinespace[2pt]
        $\forall$-\textsc{elim}         & 0.00 & 0.07 & 0 \\ \addlinespace[2pt]
        $\exists$-\textsc{elim}         & 1.26 & 0.71 & 1 \\ \addlinespace[2pt]
        \textsc{domain check}           & 0.87 & 0.71 & 1 \\
    \midrule
        \textsc{unfold def}             & 1.46 & 1.42 & 2 \\ \addlinespace[2pt]
        \textsc{use thm}                & 1.40 & 0.92 & 1 \\ \addlinespace[2pt]
        \textsc{signpost (goal)}        & 2.33 & 3.14 & 3 \\ \addlinespace[2pt]
        \textsc{signpost (concl)}       & 0.93 & 1.28 & 1 \\
    \bottomrule
  \end{tabular}
  \caption{Mean number of proof steps present in students' proofs and the corresponding number in the standard solution. Counts for $\Rightarrow$-\textsc{intro}, $\vee$-\textsc{elim}, and \textsc{signpost (case)} steps are not shown because they did not show in the standard solution, nor in the student proofs with a similar proof structure.}
  \label{tab:frequency}
\end{table}

\begin{figure}[ht]
    \centering
    \begin{minipage}{0.85\textwidth}
        \includegraphics[height=4.6cm]{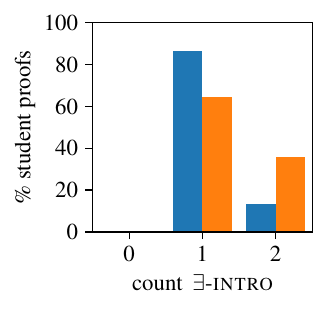}
        \hfill
        \includegraphics[height=4.6cm]{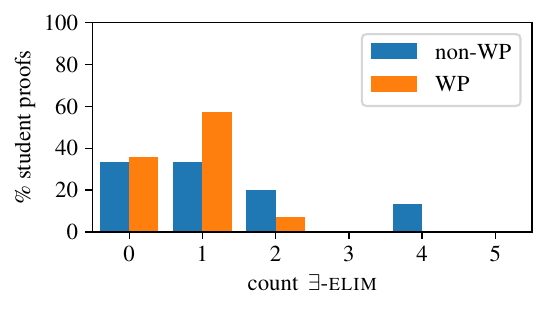}
        \\[2pt]
        \includegraphics[height=4.6cm]{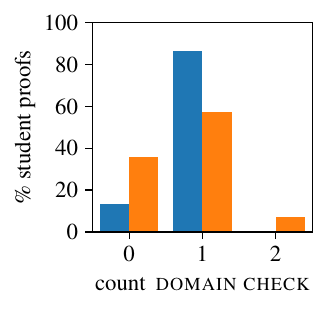}
        \hfill
        \includegraphics[height=4.6cm]{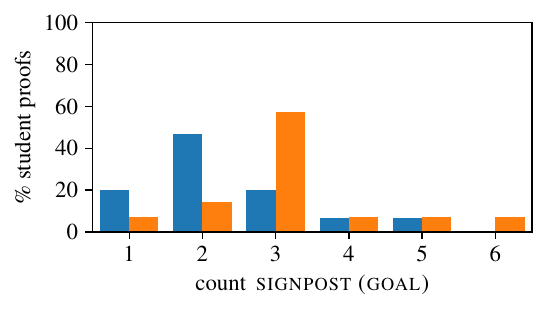}
        \\[2pt]
        \includegraphics[height=4.6cm]{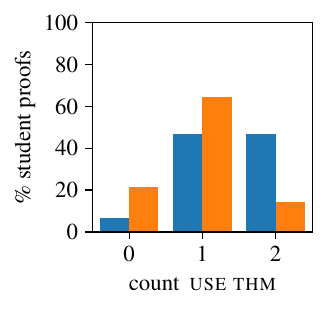}
        \hfill
        \includegraphics[height=4.6cm]{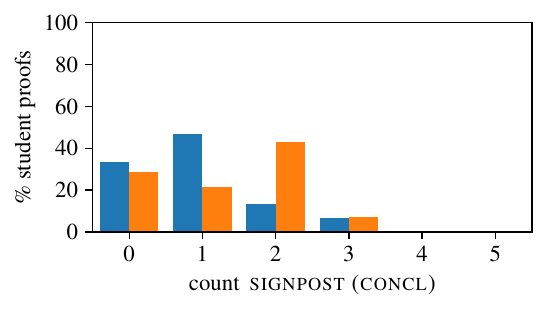}
    \end{minipage}
    \caption{Relative frequency of labeled proof steps in proofs (matching standard solution) by non-Waterproof and Waterproof students. Only proof steps with differences in distribution are show.
    }
    \label{fig:frequency}
\end{figure}

Study~I examined how often certain proof steps were used in students' proofs, comparing the groups of non-Waterproof and Waterproof users between each other and against the standard solution.
\cref{tab:frequency} contains the mean number of labeled proof steps found in both groups, together with the corresponding number of steps from the standard solution.
This data is further elaborated upon with \cref{fig:frequency}, which presents the distributions of how often students invoked certain proof steps.
Only those distributions are shown which displayed a noticeable difference between both student groups.

\cref{tab:frequency} and \cref{fig:frequency} show several differences and similarities between the two groups.
First, both non-Waterproof and Waterproof students, in the mean, used less steps for the introduction of variables in the form of "Let $x \in X$." ($\forall$-\textsc{intro}) than the standard solution, with Waterproof users including these steps least often.

Conversely, both groups included more "Choose $x := a$." ($\exists$-\textsc{intro}) steps than the standard solution, with Waterproof students using these steps the most often.
This is also visible in the first plot in \cref{fig:frequency}, which shows that Waterproof students often included such steps twice.
A possible explanation could be that these students proved the second part of the proof in a slightly different way than the standard solution, namely showing that $a \in A$  by providing an explicit choice for $\ell \in \mathbb{N}$ such that $10^\ell \cdot a \in \mathbb{N} \setminus \{ 0 \}$, a proving style that was commonly noted during the coding of the student proofs.

Next, non-Waterproof students much more often used steps of the form "Obtain such an $x$." ($\exists$-\textsc{elim}) to obtain a variable from an existence statement, with multiple instances of students from this group even using the step four times (see second plot in \cref{fig:frequency}).
The frequent use of this step is expected to be correlated to the strong use of \textsc{use thm}-steps also overrepresented in this group (see \cref{tab:frequency} and the second-to-last plot inf \cref{fig:frequency}).
During the coding process, it was namely often observed that in the second part of the proof, students would invoke some theorem, like the density of $\mathbb{Q}$ in $\mathbb{R}$, to gain access to variables satisfying some desirable properties.
These theorems claimed the existence of multiple variables, which then all needed to be introduced with such "Obtain ..."-steps.
On the contrary, Waterproof students included the $\exists$-\textsc{elim} step less often than expected based on the standard solution.
Since the use of this step varied so strongly between both groups, it is unclear how these results can be interpreted to say which group's proof structure was better in terms of this aspect.
The results from Study~II are needed to properly assess which group best followed the proof structure required here.

Furthermore, non-Waterproof students much closer matched the standard solution in how often they included the \textsc{domain check}-step, i.e., the check that their choice of $a$ indeed satisfied $a \in A$.
 A large part of Waterproof users did not include such a step at all (see the third plot in \cref{fig:frequency}).

Finally, Waterproof students much more often included signposting steps in their proofs. The fourth plot in \cref{fig:frequency} shows that most Waterproof students matched the standard solution in how often they proclaimed the goal that was going to be shown (\textsc{signpost (goal)}-steps), whereas most non-Waterproof students mentioned these goals one count less than expected.
With regards to repeating the statement that was just shown (\textsc{signpost (concl)}-steps), the sixth plot in \cref{fig:frequency} shows that most Waterproof students even performed this step one times more than expected based on the standard solution.

\subsection{Study~II: frequency of missing steps}

\begin{table}[ht]
  \centering
 \begin{tabular}{lcc}
    \toprule
        Proof step & Non-Waterproof students & Waterproof students\\
                   & ($N = 24$)           & ($N = 20$) \\
    \midrule
        $\forall$-\textsc{intro}        & 0.38 & 0.05 \\ \addlinespace[2pt]
        $\forall$-\textsc{elim}        & 0.04 & 0.05 \\ \addlinespace[2pt]
        $\exists$-\textsc{elim}         & 0.67 & 0.45 \\ \addlinespace[2pt]
        $\vee$-\textsc{elim}        & 0.17 & 0.15 \\ \addlinespace[2pt]
        \textsc{domain check}         & 0.08 & 0.30 \\ \addlinespace[2pt]
        \textsc{signpost (case)}        & 0.04 & 0.00 \\ \addlinespace[2pt]
    \bottomrule
  \end{tabular}
  \caption{Average number of missing proof steps in students' proofs. Counts of missing $\Rightarrow$-\textsc{intro} and $\exists$-\textsc{intro} steps are not shown because no missing instances of these were found.}
  \label{tab:missing}
\end{table}

\begin{figure}[ht]
    \centering
    \begin{minipage}{0.8\textwidth}
        \centering
        \includegraphics[height=4.6cm]{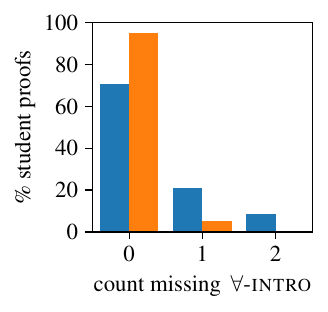}
        \hfill
        \includegraphics[height=4.6cm]{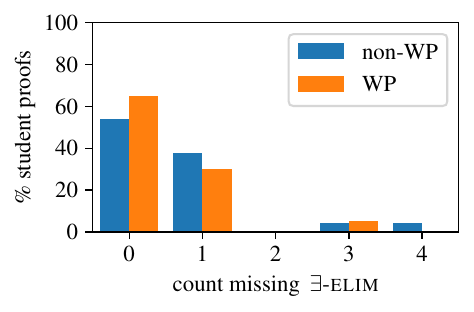}
        \\[8pt]
        \includegraphics[height=4.6cm]{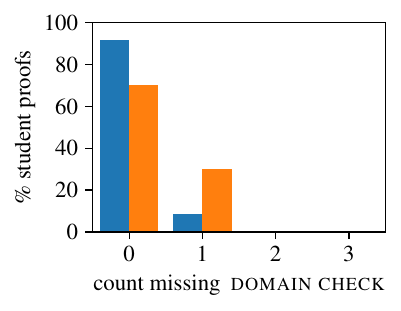}\hspace{3em}
    \end{minipage}
    \caption{Relative frequency of missing \textsc{domain check} proof step in proofs by non-Waterproof and Waterproof students. From the proof steps included in the counting of missing steps, this was the only one that showed a discernible difference in distribution between the two groups. A lower count means a better adherence to the required proof structure.}
    \label{fig:missing}
\end{figure}

Study~II examined how often certain proof steps were missing from students' proofs based on their internal logic, comparing the groups of non-Waterproof and Waterproof students.
\cref{tab:missing} contains the mean number of labeled proof steps found missing in both groups and this data is further elaborated upon with \cref{fig:missing}, which presents the distributions of how often students did not include certain proof steps.
Only those distributions are shown which displayed a noticeable difference between both student groups.

First, note that both groups showed similar rates for missing $\forall$-\textsc{elim}, $\vee$-\textsc{elim}, and \textsc{signpost (case)} steps.
Differences were found for the introduction of variables, i.e., the $\forall$-\textsc{intro} and $\exists$-\textsc{elim} steps, and for the \textsc{domain check}-step.

Waterproof students more often included the mandatory steps for introducing variables, both in the form of "Let $x \in X$." ($\forall$-\textsc{intro}) to start a $\forall$-proof and in the form of "Obtain $x$ according to ($\star$)." ($\exists$-\textsc{elim}) to use an existential variable coming from an $\exists$-statement.
In fact, the first plot in \cref{fig:missing} show that almost all Waterproof students included all the required $\forall$-\textsc{intro} steps, compared to only about 70\% of the non-Waterproof students.
The rates at which students skipped required $\exists$-\textsc{elim} are closer, but a gap remains, see the second plot in \cref{fig:missing}.
This data helps clear up the confusion about the varying number of $\exists$-\textsc{elim} steps between both student groups found in Study~I: the proof strategy that non-Waterproof students chose used more $\exists$-\textsc{elim} steps than that of Waterproof students, but Waterproof students were more likely to include these steps when they were actually required by the internal logic of their proofs.

Finally, Waterproof students more often did not perform the mandatory \textsc{domain check}-step, i.e., the check that their choice of $a$ indeed satisfied $a \in A$.
Study~I already found that these steps occurred less often in their proofs compared to those of non-Waterproof students. Now it is confirmed that these steps were also often missing from the perspective of their proofs' own logical structure, see also the third plot in \cref{fig:missing}.

\section{Discussion} \label{sec:discussion}

\subsection{Summary of results}

This study has analyzed the handwritten proofs of students who used Waterproof during a course, comparing them with the proofs of those who had not used the software, in terms of proof structure. By categorizing individual steps according to their role in a proof's structure, the students' work could be compared against a standard solution and between the two groups. Both present and missing proof structure were examined.

Students who had used Waterproof were more frequent to signposted their proofs by stating the statement that they were going to show beforehand and by repeating the result that was shown. Thoma and Iannone \cite{thoma2022abundantnumbers} also observed this goal setting behavior with students who had practiced with constructing proofs in the \textsc{Lean} theorem prover. They conjecture this to be caused by the act of proof construction in a proof assistant being strongly focused around the proof goal shown in the program's dynamic bookkeeping panel. In the Waterproof program, the inclusion of these signposting steps is also incentivized more directly: at select points, Waterproof forces students to type what they are going to show in order to continue with a proof. Similarly, the final step of a derivation also has to be of the form “We conclude that ...”. Although this statement is not actually used to repeat the global proof goal, it may have habituated students to end their handwritten proofs with a concluding statement.

Waterproof students also included more of the mandatory steps for introducing variables, both in the form of sentences like ``Let $x \in X$.'' to start the proof of a $\forall$-statement and in the form of ``Obtain $x$ according to ($\star$).'' to obtain an existential variable from an $\exists$-statement. In Waterproof it is impossible to use a variable without explicitly introducing it. That non-Waterproof students did not include such steps aligns with the findings by Lew and Mej\'ia-Ramos that students pay less attention to the introduction of variables than mathematicians \cite{lew2019linguistic}. Steps of the second form, $\exists$-elimination, were also still skipped by Waterproof students. Although not explicitly introducing existentially quantified variables is in line with mathematical practice, these steps were mandatory in this course for didactical reasons, see \cite{epp2009issuesexistential}.

The proofs of Waterproof students did, however, contain less of the necessary checks that a chosen variable indeed belonged to a required domain. This may also be explained with how students were trained to write a proof in the Waterproof software. In Waterproof, a statement like “$\exists\,\delta > 0\,,\,\dots$”, for example, is denoted with the more bare-bones logical formula “$\exists\,\delta \in \mathbb{R}\,,~\delta > 0~\wedge\,\dots$”. The corresponding check that $\delta > 0$ then just becomes one of the explicitly stated proof goals. Thus, students were not trained to recognize that the more concise notation “$\exists\,\delta > 0\,,\,\dots$” required the additional check that indeed $\delta > 0$ for their choice of $\delta$.

As already mentioned in the \emph{\nameref{sec:intro}}, these differences between the proofs of Waterproof and non-Waterproof students could not be extrapolated to statements about Waterproof's impact on student learning.
Students were free to choose whether they wanted to use the program or not and this resulted in the distribution of students among the two groups to be unbalanced. The student survey revealed that the students that used Waterproof in the median scored lower on two relevant prior courses than their peers who had not used the program. This was a little surprising, since it is often thought that proof assistants are mainly used by higher performing students. We suspect that the lower performing students were more inclined to use Waterproof because they believed that using the software would help them pass the difficult Analysis~1 course.

\subsection{Practical implications}

The close inspection of how often certain proof steps were used or omitted in students' handwritten proofs led to several recommendations for the Waterproof software. These are expected to improve how well students adhere to the proof structure required in the course.

\begin{enumerate}[label = \roman*]
    \item Implement the conventional notation for quantifiers with an additional constraint on the domain of the variable, i.e., allow for writing statements of the form “$\exists\,\delta > 0\,,\,\dots$”\footnote{How this is best achieved in type theory-based proof assistants like \textsc{Rocq} and \textsc{Lean} is part of ongoing research, especially for membership of the subsets $\mathbb{N}, \mathbb{Z}, \mathbb{Q} \subset \mathbb{R}$\,. Although subsets are commonly implemented as predicates for ease of use, this approach is not taken for these number systems which are often already implemented as types of their own. This is also the case in the current Waterproof library. Bertot and Portet \cite{bertot2025onenumeric}, however, demonstrate that actually treating these subsets as predicates over a larger number system like $\mathbb{R}$ yields a formalization that better matches mathematical practice and is simpler to teach.} instead of the formulation ``$\exists\,\delta \in \mathbb{R}\,, \delta > 0~\wedge \,\dots$'' that is currently employed in Waterproof. Moreover, implement the check that the user-specified variable indeed satisfies this additional property, in this case $\delta > 0$\,,  as an explicit and distinct proof step. This is expected to prevent Waterproof students from skipping such checks in their handwritten proofs.

    \item Improve the feedback when students do not introduce variables coming from $\exists$-statements. Currently, Waterproof's feedback only consists of a generic error message stating that the variable has not yet been introduced. It does not offer suggestions for what could be done instead. A larger focus on these steps may help prevent students from skipping these in their handwritten work.

    \item A more minor point: allow students to directly conclude that a term belongs to a given subset based on the shape of the term. For example, given a set $B := \{ b \in \mathbb{R} \mid \exists\,\ell \in \mathbb{N}\,,\, b = 10 - \ell \}\,$, it should be possible to directly state that $10 - k \in B\,$ given some previously defined $k \in \mathbb{N}\,$. This should stop students from thinking that they have to prove obvious statements like $\exists\,\ell \in \mathbb{N}\,,\, 10-k = 10 - \ell\,$, i.e., the expanded expression for $10 - k \in B \,$.
\end{enumerate}

Although not related to the examination of proof structure, it was also noticed during the research that Waterproof provides a lot of feedback, but only limited \emph{feedforward}, meaning guidance that is given before the student writes down a proof step instead of after. Hence, it is suggested to:

\begin{enumerate}[label = \roman*,start=4]
    \item Have Waterproof provide more feedforward on how to use assumptions and intermediate claims. Currently, Waterproof’s “help” function only gives hints for how to deal with logical symbols in the proof's goal, such as the suggestion to “Take $x \in A$.'' to start the proof of a statement of the form “$\forall\, x \in A\,,\,\dots$''. Similar support is not yet available for how to use such quantifiers when they appear in hypotheses.
\end{enumerate}

\begin{figure}[ht]
    \centering
    \includegraphics[width=0.83\linewidth]{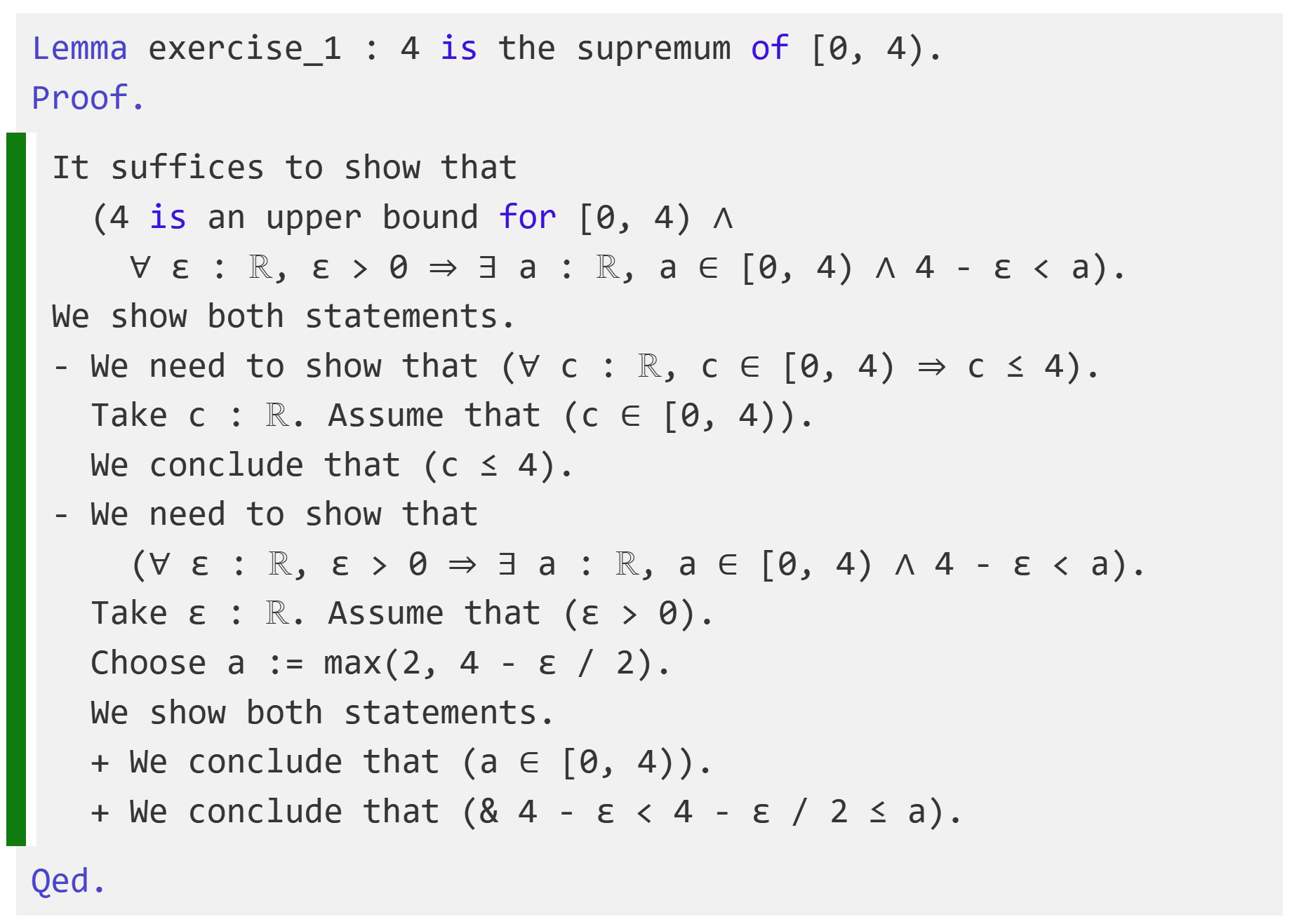}
    \caption{Example of Waterproof's old proof writing language used during this investigation.}
    \label{fig:oldprooflanguage}
    ~\\
    \vfill
    
    \includegraphics[width=0.83\linewidth]{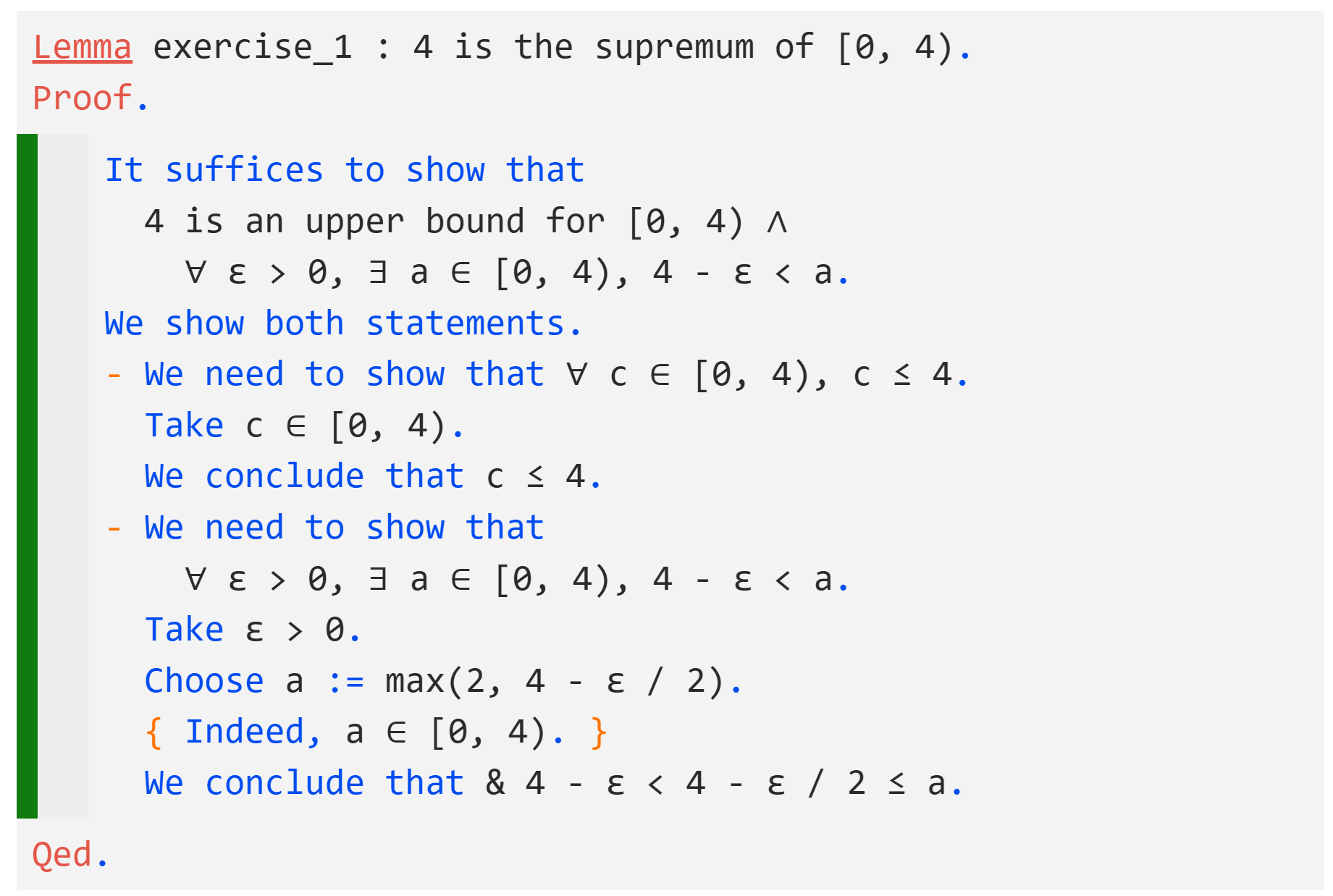}
    \caption{Example of Waterproof's new proof writing language implementing recommendation~i. Note also the improved syntax highlighting and the removal of parentheses. These features were implemented based on recommendations from a usability study \cite{wemmenhove2025servicedesign} to help students prevent and overcome syntax errors.}
    \label{fig:newprooflanguage}
\end{figure}

Recommendations i, ii, and iv have been implemented in a newer version of the Waterproof software (coq-waterproof, version 2.2.0) used during the course in academic year 2024/2025.
The difference between Waterproof's old and revised proof writing language is demonstrated with \cref{fig:oldprooflanguage,fig:newprooflanguage}. Note the use of notation like ``$\forall\,\varepsilon > 0\,,\,...$'' and the ``Indeed, ...'' proof step in the new version in \cref{fig:newprooflanguage}.
The course teachers' experience has been that many of this year's students indeed included these explicit steps to check the additional constraint on a variable's domain. Moreover, when the lecturer forgot such steps during lectures, students immediately pointed this out. These observations further confirm that the students picked up the behavior that was encouraged by the tool.

\subsection{Limitations and future work}

This study only investigated a single exam exercise, one which Waterproof and non-Waterproof students achieved comparable scores on. With the exception of the steps mentioned above, students’ use and skipping of proof steps in this exercise was also similar. An analysis of students' answers to a different exam exercises with a larger gap in points, and hence in the quality, may reveal stronger differences in terms of proof structure.

The concept of proof structure was measured in terms of the presence and absence of proof steps, which only grants limited insight into the quality of the proof structure. Some mistakes in proof structure are not captured with this method, like when students unconsciously replace $\exists \delta\, \forall x$-shaped goals with $\forall x\, \exists \delta$-shaped ones, as investigated by Durand-Guerrier and Arsac \cite{durandguerrier2005issuesae}. The same goes for common mistakes with the use of existentially quantified variables as described by Epp \cite{epp2009issuesexistential} and the construction of correct proof frameworks for proving nested implications as examined by Zandieh, Roh, and Knapp~\cite{zandieh2014issuesconditional}. Furthermore, proof structure in itself only goes so far as a measure of a proof's quality. During the coding of student solutions, it was sometimes noted that although there was plenty wrong with a student's mathematical argument, there was nothing that could be remarked on the proof structure. Future work could hence also take better into account the correctness of students' claims.

The difference in performance between the two student groups at the start of the course prevented conclusions from being drawn on the impact of Waterproof on student learning. This unbalance could be addressed in a future study by splitting the student population into an experimental and a control group. The carrying out of such a study in the setting of an actual course would require more work to motivate students to participate. At least at our university, the ethical regulations say that \emph{in a course} access to a tool which is expected to positively impact students' grades cannot be locked behind participation in a study, since this does not truely give students the option to freely consent to participation. As such, the tool would need to be available to non-participating students as well, and students may not want to risk getting a lower grade if they are assigned to the control group.

Whereas this study focused on students’ proof production, proof comprehension is also a key skill for mathematics students. Earlier research states that students pay little attention to proof structure and communicative phrases while reading proofs \cite{alcock2015eyetracking, selden2003proofcomprehension}. It would thus be interesting to evaluate Waterproof’s impact on students' proof reading behavior as well.

\clearpage 

\section{Conclusion}

This article has examined the differences and similarities between the handwritten proofs of students who used Waterproof during the Analysis~1 course and of those who did not use the software in terms of proof structure. The notion of proof structure was operationalized using Selden and Selden’s concept of a proof framework \cite{selden1995proofframework} supplemented with ideas and terminology from formal logic. This resulted in a coding scheme for labeling individual proof steps according to their role in structuring a proof and for identifying missing steps. This method allowed for measuring how well a student's proof adhered to the structure required by the rules of logic and course conventions. The coding scheme was used to compare students’ proofs in terms of the frequencies with which these structural proof steps were present, in both groups and in a standard solution, and in terms of how often these proof steps were missing according to the internal logic of the student proof.

Students from both groups used the structural proof steps in similar amounts, except for three aspects: students who had worked with Waterproof (1) more often introduced their variables, (2)~more often signposted their proofs, but (3) also more often omitted to check whether a specified variable satisfied the extra condition placed on that variable as part of its quantification. 
All these aspects were explained by the type of behavior that students were trained in with Waterproof. The issue in point~(3) was addressed ahead of the subsequent iteration of the course by following several of the recommendations presented in this article. The comparison with the standard solution pointed to additional directions for improvement as well. To summarize, students became skilled at the type of behavior that they had practiced with in Waterproof. To increase its effectiveness, the tool should further be designed such that it reinforces behavior that aligns with the learning objectives of the course.

\section*{Acknowledgments}
The authors would like to thank Thomais Karavi for her helpful input and feedback, for sharing her knowledge and experience in mathematics education research.

\section*{Author contributions}

The author's individual contributions to this article are as listed below as described using the Contributer Role Taxonomy (CRediT)\footnote{See \url{https://credit.niso.org/}}.

\begin{description}[leftmargin=\leftmargini,labelindent=\parindent]
    \item [Jelle Wemmenhove.]
    Conceptualization (supporting). Methodology (lead). Data curation. Formal analysis. Writing – original draft (lead). Writing - review and editing (lead). 
    \item [Nick Hoofd.]
    Conceptualization (lead). Methodology (supporting). Investigation. Data curation. Formal analysis. Writing - original draft. Writing - review and editing.
    \item [Alexander Sch\"uler-Meyer.]
    Conceptualization (supporting). Supervision. Writing - review and editing.
    \item[Jim Portegies.]
    Conceptualization (supporting). Supervision. Writing - original draft. Writing - review and editing.
\end{description}

\nocite{*}
\bibliographystyle{eptcs}
\bibliography{references}

\begin{thebibliography}{10}
\providecommand{\bibitemdeclare}[2]{}
\providecommand{\surnamestart}{}
\providecommand{\surnameend}{}
\providecommand{\urlprefix}{Available at }
\providecommand{\url}[1]{\texttt{#1}}
\providecommand{\href}[2]{\texttt{#2}}
\providecommand{\urlalt}[2]{\href{#1}{#2}}
\providecommand{\doi}[1]{doi:\urlalt{https://doi.org/#1}{#1}}
\providecommand{\eprint}[1]{arXiv:\urlalt{https://arxiv.org/abs/#1}{#1}}
\providecommand{\bibinfo}[2]{#2}

\bibitemdeclare{article}{alcock2015eyetracking}
\bibitem{alcock2015eyetracking}
\bibinfo{author}{Lara \surnamestart Alcock\surnameend}, \bibinfo{author}{Mark
  \surnamestart Hodds\surnameend}, \bibinfo{author}{Somali \surnamestart
  Roy\surnameend} \& \bibinfo{author}{Matthew \surnamestart Inglis\surnameend}
  (\bibinfo{year}{2015}): \emph{\bibinfo{title}{Investigating and improving
  undergraduate proof comprehension}}.
\newblock {\slshape \bibinfo{journal}{Notices of the American Mathematical
  Society}} \bibinfo{volume}{62}(\bibinfo{number}{7}), pp.
  \bibinfo{pages}{742--752}, \doi{10.1090/noti1263}.

\bibitemdeclare{incollection}{avigad2019course}
\bibitem{avigad2019course}
\bibinfo{author}{Jeremy \surnamestart Avigad\surnameend}
  (\bibinfo{year}{2019}): \emph{\bibinfo{title}{Learning Logic and Proof with
  an Interactive Theorem Prover}}.
\newblock In \bibinfo{editor}{Gila \surnamestart Hanna\surnameend},
  \bibinfo{editor}{David~A. \surnamestart Reid\surnameend} \&
  \bibinfo{editor}{Michael \surnamestart de~Villiers\surnameend}, editors:
  {\slshape \bibinfo{booktitle}{Proof Technology in Mathematics Research and
  Teaching}}, \bibinfo{publisher}{Springer International Publishing},
  \bibinfo{address}{Cham}, pp. \bibinfo{pages}{277--290},
  \doi{10.1007/978-3-030-28483-1_13}.

\bibitemdeclare{inproceedings}{bartzia2022apriori}
\bibitem{bartzia2022apriori}
\bibinfo{author}{Evmorfia \surnamestart Bartzia\surnameend},
  \bibinfo{author}{Antoine \surnamestart Meyer\surnameend} \&
  \bibinfo{author}{Julien \surnamestart Narboux\surnameend}
  (\bibinfo{year}{2022}): \emph{\bibinfo{title}{Proof assistants for
  undergraduate mathematics and computer science education: elements of a
  priori analysis}}.
\newblock In \bibinfo{editor}{Mar{\'i}a \surnamestart Trigueros\surnameend},
  \bibinfo{editor}{Berta \surnamestart Barquero\surnameend},
  \bibinfo{editor}{Reinhard \surnamestart Hochmuth\surnameend} \&
  \bibinfo{editor}{Jana \surnamestart Peter\surnameend}, editors: {\slshape
  \bibinfo{booktitle}{INDRUM 2022: Fourth conference of the International
  Network for Didactic Research in University Mathematics}},
  \bibinfo{organization}{Reinhard Hochmuth}, \bibinfo{address}{Hannover,
  Germany}, pp. \bibinfo{pages}{253--262}.
\newblock \urlprefix\url{https://hal.science/hal-03648357}.

\bibitemdeclare{inproceedings}{bertot2025onenumeric}
\bibitem{bertot2025onenumeric}
\bibinfo{author}{Yves \surnamestart Bertot\surnameend} \&
  \bibinfo{author}{Thomas \surnamestart Portet\surnameend}
  (\bibinfo{year}{2025}): \emph{\bibinfo{title}{Chassez le naturel dans la
  formalisation des math{\'e}matiques}}.
\newblock In: {\slshape \bibinfo{booktitle}{36es Journ{\'e}es Francophones des
  Langages Applicatifs (JFLA 2025)}}, \bibinfo{address}{Roiff{\'e}, France}.
\newblock \urlprefix\url{https://inria.hal.science/hal-04757635}.

\bibitemdeclare{misc}{leanpanel2021teaching}
\bibitem{leanpanel2021teaching}
\bibinfo{author}{Jasmin \surnamestart Blanchette\surnameend},
  \bibinfo{author}{Jeremy \surnamestart Avigad\surnameend},
  \bibinfo{author}{Julien \surnamestart Narboux\surnameend},
  \bibinfo{author}{Heather \surnamestart Macbeth\surnameend},
  \bibinfo{author}{Gihan \surnamestart Marasingha\surnameend} \&
  \bibinfo{author}{Patrick \surnamestart Massot\surnameend}
  (\bibinfo{year}{2021}): \emph{\bibinfo{title}{Panel: Teaching with proof
  assistants}}.
\newblock
  \urlprefix\url{https://leanprover-community.github.io/lt2021/schedule.html}.
\newblock \bibinfo{note}{Lean Together 2021}.

\bibitemdeclare{inproceedings}{bohne2018didacticalmehtod}
\bibitem{bohne2018didacticalmehtod}
\bibinfo{author}{Sebastian \surnamestart B\"ohne\surnameend} \&
  \bibinfo{author}{Christoph \surnamestart Kreitz\surnameend}
  (\bibinfo{year}{2018}): \emph{\bibinfo{title}{Learning how to Prove: From the
  Coq Proof Assistant to Textbook Style}}.
\newblock In \bibinfo{editor}{Pedro \surnamestart Quaresma\surnameend} \&
  \bibinfo{editor}{Walther \surnamestart Neuper\surnameend}, editors: {\slshape
  \bibinfo{booktitle}{Proceedings 6th International Workshop on Theorem proving
  components for Educational software. ThEdu'17}}, {\slshape
  \bibinfo{series}{Electronic Proceedings in Theoretical Computer Science
  (EPTCS)}} \bibinfo{volume}{267}, \bibinfo{publisher}{Open Publishing
  Association}, pp. \bibinfo{pages}{1--18}, \doi{10.4204/EPTCS.267.1}.

\bibitemdeclare{inproceedings}{carl2022diprocheexperiments}
\bibitem{carl2022diprocheexperiments}
\bibinfo{author}{Merlin \surnamestart Carl\surnameend},
  \bibinfo{author}{Hinrich \surnamestart Lorenzen\surnameend} \&
  \bibinfo{author}{Michael \surnamestart Schmitz\surnameend}
  (\bibinfo{year}{2022}): \emph{\bibinfo{title}{Natural Language Proof Checking
  in Introduction to Proof Classes - First Experiences with {Diproche}}}.
\newblock In \bibinfo{editor}{Jo\~ao \surnamestart Marcos\surnameend},
  \bibinfo{editor}{Walther \surnamestart Neuper\surnameend} \&
  \bibinfo{editor}{Pedro \surnamestart Quaresma\surnameend}, editors: {\slshape
  \bibinfo{booktitle}{Proceedings 10th International Workshop on Theorem
  Proving Components for Educational Software. ThEdu'21}}, {\slshape
  \bibinfo{series}{Electronic Proceedings in Theoretical Computer Science
  (EPTCS)}} \bibinfo{volume}{354}, \bibinfo{publisher}{Open Publishing
  Association}, pp. \bibinfo{pages}{59--70}, \doi{10.4204/EPTCS.354.5}.

\bibitemdeclare{book}{copi1954naturaldeduction}
\bibitem{copi1954naturaldeduction}
\bibinfo{author}{Irving~M. \surnamestart Copi\surnameend}
  (\bibinfo{year}{1954}): \emph{\bibinfo{title}{Symbolic Logic}}.
\newblock \bibinfo{publisher}{Macmillan}, \bibinfo{address}{New York}.
\newblock \bibinfo{note}{2nd ed}.

\bibitemdeclare{article}{martino2023review}
\bibitem{martino2023review}
\bibinfo{author}{Pietro \surnamestart Di~Martino\surnameend},
  \bibinfo{author}{Gregorio \surnamestart Francesca\surnameend} \&
  \bibinfo{author}{Paola \surnamestart Iannone\surnameend}
  (\bibinfo{year}{2023}): \emph{\bibinfo{title}{The transition from school to
  university in mathematics education research: new trends and ideas from a
  systematic literature review}}.
\newblock {\slshape \bibinfo{journal}{Educational Studies in Mathematics}}
  \bibinfo{volume}{113}(\bibinfo{number}{1}), pp. \bibinfo{pages}{7--34},
  \doi{10.1007/s10649-022-10194-w}.

\bibitemdeclare{article}{durandguerrier2005issuesae}
\bibitem{durandguerrier2005issuesae}
\bibinfo{author}{Viviane \surnamestart Durand-Guerrier\surnameend} \&
  \bibinfo{author}{Gilbert \surnamestart Arsac\surnameend}
  (\bibinfo{year}{2005}): \emph{\bibinfo{title}{An Epistemological and Didactic
  Study of a Specific Calculus Reasoning Rule}}.
\newblock {\slshape \bibinfo{journal}{Educational Studies in Mathematics}}
  \bibinfo{volume}{60}(\bibinfo{number}{2}), pp. \bibinfo{pages}{149--172},
  \doi{10.1007/s10649-005-5614-y}.

\bibitemdeclare{inproceedings}{epp2009issuesexistential}
\bibitem{epp2009issuesexistential}
\bibinfo{author}{Susanna \surnamestart Epp\surnameend} (\bibinfo{year}{2009}):
  \emph{\bibinfo{title}{Proof issues with existential quantification}}.
\newblock In: {\slshape \bibinfo{booktitle}{Proceedings of the ICMI study 19
  conference: Proof and Proving in Mathematics Education}},
  \bibinfo{volume}{1}, pp. \bibinfo{pages}{154--159}.

\bibitemdeclare{article}{fukawaconnelly2012succesfulproofcharacteristics}
\bibitem{fukawaconnelly2012succesfulproofcharacteristics}
\bibinfo{author}{Timothy \surnamestart Fukawa-Connelly\surnameend}
  (\bibinfo{year}{2012}): \emph{\bibinfo{title}{Classroom sociomathematical
  norms for proof presentation in undergraduate in abstract algebra}}.
\newblock {\slshape \bibinfo{journal}{The Journal of Mathematical Behavior}}
  \bibinfo{volume}{31}(\bibinfo{number}{3}), pp. \bibinfo{pages}{401--416},
  \doi{10.1016/j.jmathb.2012.04.002}.

\bibitemdeclare{article}{gentzen1935naturaldeduction1}
\bibitem{gentzen1935naturaldeduction1}
\bibinfo{author}{Gerhard \surnamestart Gentzen\surnameend}
  (\bibinfo{year}{1935}): \emph{\bibinfo{title}{Untersuchungen \"uber das
  logische Schlie{\ss}en. I}}.
\newblock {\slshape \bibinfo{journal}{Mathematische Zeitschrift}}
  \bibinfo{volume}{39}, pp. \bibinfo{pages}{176--210},
  \doi{10.1007/BF01201353}.

\bibitemdeclare{article}{gentzen1935naturaldeduction2}
\bibitem{gentzen1935naturaldeduction2}
\bibinfo{author}{Gerhard \surnamestart Gentzen\surnameend}
  (\bibinfo{year}{1935}): \emph{\bibinfo{title}{Untersuchungen \"uber das
  logische Schlie{\ss}en. II}}.
\newblock {\slshape \bibinfo{journal}{Mathematische Zeitschrift}}
  \bibinfo{volume}{39}, pp. \bibinfo{pages}{405--431},
  \doi{10.1007/BF01201363}.

\bibitemdeclare{article}{hanna2024lean}
\bibitem{hanna2024lean}
\bibinfo{author}{Gila \surnamestart Hanna\surnameend}, \bibinfo{author}{Brendan
  \surnamestart Larvor\surnameend} \& \bibinfo{author}{Xiaoheng~Kitty
  \surnamestart Yan\surnameend} (\bibinfo{year}{2024}):
  \emph{\bibinfo{title}{Using the proof assistant {Lean} in undergraduate
  mathematics classrooms.}}
\newblock {\slshape \bibinfo{journal}{ZDM Mathematics Education}}
  \bibinfo{volume}{56}, p. \bibinfo{pages}{1517–1529},
  \doi{10.1007/s11858-024-01577-9}.

\bibitemdeclare{article}{iannone2025teachingwithlean}
\bibitem{iannone2025teachingwithlean}
\bibinfo{author}{Paola \surnamestart Iannone\surnameend},
  \bibinfo{author}{Gihan \surnamestart Marasingha\surnameend} \&
  \bibinfo{author}{Athina \surnamestart Thoma\surnameend}
  (\bibinfo{year}{2025}): \emph{\bibinfo{title}{Teaching Mathematics with Lean:
  Interactive Theorem Provers in the Classroom}}.
\newblock {\slshape \bibinfo{journal}{Notices of the American Mathematical
  Society}} \bibinfo{volume}{72}(\bibinfo{number}{7}), pp.
  \bibinfo{pages}{740--747}, \doi{10.1090/noti3184}.
\newblock
  \urlprefix\url{https://www.ams.org/journals/notices/202507/rnoti-p740.pdf}.

\bibitemdeclare{article}{iannone2024lean}
\bibitem{iannone2024lean}
\bibinfo{author}{Paola \surnamestart Iannone\surnameend} \&
  \bibinfo{author}{Athina \surnamestart Thoma\surnameend}
  (\bibinfo{year}{2024}): \emph{\bibinfo{title}{Interactive theorem provers for
  university mathematics: an exploratory study of students’ perceptions}}.
\newblock {\slshape \bibinfo{journal}{International Journal of Mathematical
  Education in Science and Technology}}
  \bibinfo{volume}{55}(\bibinfo{number}{10}), pp. \bibinfo{pages}{2622--2644},
  \doi{10.1080/0020739X.2023.2178981}.

\bibitemdeclare{inproceedings}{karsten2023proofbuddy}
\bibitem{karsten2023proofbuddy}
\bibinfo{author}{Nadine \surnamestart Karsten\surnameend},
  \bibinfo{author}{Frederik~Krogsdal \surnamestart Jacobsen\surnameend},
  \bibinfo{author}{Kim~Jana \surnamestart Eiken\surnameend},
  \bibinfo{author}{Uwe \surnamestart Nestmann\surnameend} \&
  \bibinfo{author}{J\o{}rgen \surnamestart Villadsen\surnameend}
  (\bibinfo{year}{2023}): \emph{\bibinfo{title}{ProofBuddy: A Proof Assistant
  for Learning and Monitoring}}.
\newblock In \bibinfo{editor}{Elena \surnamestart Machkasova\surnameend},
  editor: {\slshape \bibinfo{booktitle}{Proceedings Twelfth International
  Workshop on Trends in Functional Programming in Education. TFPIE 2023}},
  {\slshape \bibinfo{series}{Electronic Proceedings in Theoretical Computer
  Science}} \bibinfo{volume}{382}, \bibinfo{publisher}{Open Publishing
  Association}, pp. \bibinfo{pages}{1--21}, \doi{10.4204/EPTCS.382.1}.

\bibitemdeclare{article}{kerjean2022frenchexperiments}
\bibitem{kerjean2022frenchexperiments}
\bibinfo{author}{Marie \surnamestart Kerjean\surnameend},
  \bibinfo{author}{Fr\'ed\'eric \surnamestart Le~Roux\surnameend},
  \bibinfo{author}{Patrick \surnamestart Massot\surnameend},
  \bibinfo{author}{Micaela \surnamestart Mayero\surnameend},
  \bibinfo{author}{Zo\'e \surnamestart Mesnil\surnameend},
  \bibinfo{author}{Simon \surnamestart Modeste\surnameend},
  \bibinfo{author}{Julien \surnamestart Narboux\surnameend} \&
  \bibinfo{author}{Pierre \surnamestart Rousselin\surnameend}
  (\bibinfo{year}{2022}): \emph{\bibinfo{title}{Utilisation des assistants de
  preuves pour l’enseignement en {L1}: Retours d'exp\'eriences.}}
\newblock {\slshape \bibinfo{journal}{La Gazette de la Soci\'et\'e
  Math\'ematique de France}} \bibinfo{volume}{174}, pp.
  \bibinfo{pages}{35--55}.
\newblock
  \urlprefix\url{https://smf.emath.fr/publications/la-gazette-de-la-societe-mathematique-de-france-174-octobre-2022}.

\bibitemdeclare{inproceedings}{knobelsdorf2017coqprovingtasks}
\bibitem{knobelsdorf2017coqprovingtasks}
\bibinfo{author}{Maria \surnamestart Knobelsdorf\surnameend},
  \bibinfo{author}{Christiane \surnamestart Frede\surnameend},
  \bibinfo{author}{Sebastian \surnamestart B\"{o}hne\surnameend} \&
  \bibinfo{author}{Christoph \surnamestart Kreitz\surnameend}
  (\bibinfo{year}{2017}): \emph{\bibinfo{title}{Theorem Provers as a Learning
  Tool in Theory of Computation}}.
\newblock In: {\slshape \bibinfo{booktitle}{Proceedings of the 2017 ACM
  Conference on International Computing Education Research}},
  \bibinfo{series}{ICER'17}, \bibinfo{publisher}{Association for Computing
  Machinery}, \bibinfo{address}{New York, NY, USA}, pp.
  \bibinfo{pages}{83–--92}, \doi{10.1145/3105726.3106184}.

\bibitemdeclare{misc}{deaduction2020repo}
\bibitem{deaduction2020repo}
\bibinfo{author}{Fr\'ed\'eric \surnamestart Le~Roux\surnameend},
  \bibinfo{author}{Marguerite \surnamestart Bin\surnameend},
  \bibinfo{author}{Florian \surnamestart Dupeyron\surnameend} \&
  \bibinfo{author}{Antoine \surnamestart Leudi\`ere\surnameend}
  (\bibinfo{year}{2022}): \emph{\bibinfo{title}{d$\exists\forall$duction}}.
\newblock
  \urlprefix\url{https://perso.imj-prg.fr/frederic-leroux/d∃∀duction/}.
\newblock \bibinfo{note}{Accessed: 21-02-2025.}

\bibitemdeclare{article}{lew2019linguistic}
\bibitem{lew2019linguistic}
\bibinfo{author}{Kristen \surnamestart Lew\surnameend} \&
  \bibinfo{author}{Juan~Pablo \surnamestart Mej{\'\i}a-Ramos\surnameend}
  (\bibinfo{year}{2019}): \emph{\bibinfo{title}{Linguistic conventions of
  mathematical proof writing at the undergraduate level: Mathematicians' and
  students' perspectives}}.
\newblock {\slshape \bibinfo{journal}{Journal for Research in Mathematics
  Education}} \bibinfo{volume}{50}(\bibinfo{number}{2}), pp.
  \bibinfo{pages}{121--155}, \doi{10.5951/jresematheduc.50.2.0121}.

\bibitemdeclare{inproceedings}{massot2024leanverbose}
\bibitem{massot2024leanverbose}
\bibinfo{author}{Patrick \surnamestart Massot\surnameend}
  (\bibinfo{year}{2024}): \emph{\bibinfo{title}{Teaching Mathematics Using Lean
  and Controlled Natural Language}}.
\newblock In \bibinfo{editor}{Yves \surnamestart Bertot\surnameend},
  \bibinfo{editor}{Temur \surnamestart Kutsia\surnameend} \&
  \bibinfo{editor}{Michael \surnamestart Norrish\surnameend}, editors:
  {\slshape \bibinfo{booktitle}{15th International Conference on Interactive
  Theorem Proving (ITP 2024)}}, {\slshape \bibinfo{series}{Leibniz
  International Proceedings in Informatics (LIPIcs)}} \bibinfo{volume}{309},
  \bibinfo{publisher}{Schloss Dagstuhl -- Leibniz-Zentrum f{\"u}r Informatik},
  \bibinfo{address}{Dagstuhl, Germany}, pp. \bibinfo{pages}{27:1--27:19},
  \doi{10.4230/LIPIcs.ITP.2024.27}.

\bibitemdeclare{inproceedings}{tranminh2024survey}
\bibitem{tranminh2024survey}
\bibinfo{author}{Fr{\'e}d{\'e}ric~Tran \surnamestart Minh\surnameend},
  \bibinfo{author}{Laure \surnamestart Gonnord\surnameend} \&
  \bibinfo{author}{Julien \surnamestart Narboux\surnameend}
  (\bibinfo{year}{2025}): \emph{\bibinfo{title}{Proof assistants for teaching:
  a survey}}.
\newblock In \bibinfo{editor}{Julien \surnamestart Narboux\surnameend},
  \bibinfo{editor}{Walther \surnamestart Neuper\surnameend} \&
  \bibinfo{editor}{Pedro \surnamestart Quaresma\surnameend}, editors: {\slshape
  \bibinfo{booktitle}{Proceedings 13th International Workshop on Theorem
  proving components for Educational software. (ThEdu'24)}}, {\slshape
  \bibinfo{series}{Electronic Proceedings in Theoretical Computer Science
  (EPTCS)}} \bibinfo{volume}{419}, \bibinfo{publisher}{Open Publishing
  Association}, pp. \bibinfo{pages}{1--27}, \doi{10.4204/EPTCS.419.1}.
\newblock \urlprefix\url{https://hal.science/hal-04705580}.

\bibitemdeclare{article}{selden2003proofcomprehension}
\bibitem{selden2003proofcomprehension}
\bibinfo{author}{Annie \surnamestart Selden\surnameend} \&
  \bibinfo{author}{John \surnamestart Selden\surnameend}
  (\bibinfo{year}{2003}): \emph{\bibinfo{title}{Validations of Proofs
  Considered as Texts: Can Undergraduates Tell Whether an Argument Proves a
  Theorem?}}
\newblock {\slshape \bibinfo{journal}{Journal for Research in Mathematics
  Education}} \bibinfo{volume}{34}(\bibinfo{number}{1}), pp.
  \bibinfo{pages}{4--36}, \doi{10.2307/30034698}.
\newblock \urlprefix\url{http://www.jstor.org/stable/30034698}.

\bibitemdeclare{article}{selden2018proofframeworkstarted}
\bibitem{selden2018proofframeworkstarted}
\bibinfo{author}{Annie \surnamestart Selden\surnameend}, \bibinfo{author}{John
  \surnamestart Selden\surnameend} \& \bibinfo{author}{Ahmed \surnamestart
  Benkhalti\surnameend} (\bibinfo{year}{2018}): \emph{\bibinfo{title}{Proof
  Frameworks: A Way to Get Started}}.
\newblock {\slshape \bibinfo{journal}{PRIMUS}}
  \bibinfo{volume}{28}(\bibinfo{number}{1}), pp. \bibinfo{pages}{31--45},
  \doi{10.1080/10511970.2017.1355858}.

\bibitemdeclare{article}{selden1995proofframework}
\bibitem{selden1995proofframework}
\bibinfo{author}{John \surnamestart Selden\surnameend} \&
  \bibinfo{author}{Annie \surnamestart Selden\surnameend}
  (\bibinfo{year}{1995}): \emph{\bibinfo{title}{Unpacking the logic of
  mathematical statements}}.
\newblock {\slshape \bibinfo{journal}{Educational Studies in Mathematics}}
  \bibinfo{volume}{29}(\bibinfo{number}{2}), pp. \bibinfo{pages}{123--151},
  \doi{10.1007/BF01274210}.

\bibitemdeclare{incollection}{selden2010formalproblem}
\bibitem{selden2010formalproblem}
\bibinfo{author}{John \surnamestart Selden\surnameend} \&
  \bibinfo{author}{Annie \surnamestart Selden\surnameend}
  (\bibinfo{year}{2009}): \emph{\bibinfo{title}{Teaching Proving by
  Coordinating Aspects of Proofs with Students' Abilities}}.
\newblock In \bibinfo{editor}{Despina~A. \surnamestart Stylianou\surnameend},
  \bibinfo{editor}{Maria~L. \surnamestart Blanton\surnameend} \&
  \bibinfo{editor}{Eric~J. \surnamestart Knuth\surnameend}, editors: {\slshape
  \bibinfo{booktitle}{Teaching and Learning Proof Across the Grades: a K-16
  perspective}}, chapter~\bibinfo{chapter}{20}, \bibinfo{publisher}{Routledge},
  pp. \bibinfo{pages}{339--354}, \doi{10.4324/9780203882009}.

\bibitemdeclare{article}{thoma2022abundantnumbers}
\bibitem{thoma2022abundantnumbers}
\bibinfo{author}{Athina \surnamestart Thoma\surnameend} \&
  \bibinfo{author}{Paola \surnamestart Iannone\surnameend}
  (\bibinfo{year}{2022}): \emph{\bibinfo{title}{Learning about Proof with the
  Theorem Prover {LEAN}: the Abundant Numbers Task}}.
\newblock {\slshape \bibinfo{journal}{International Journal of Research in
  Undergraduate Mathematics Education}}
  \bibinfo{volume}{8}(\bibinfo{number}{1}), pp. \bibinfo{pages}{64--93},
  \doi{10.1007/s40753-021-00140-1}.

\bibitemdeclare{inproceedings}{wemmenhove2024waterproof}
\bibitem{wemmenhove2024waterproof}
\bibinfo{author}{Jelle \surnamestart Wemmenhove\surnameend},
  \bibinfo{author}{Dick \surnamestart Arends\surnameend},
  \bibinfo{author}{Thijs \surnamestart Beurskens\surnameend},
  \bibinfo{author}{Maitreyee \surnamestart Bhaid\surnameend},
  \bibinfo{author}{Sean \surnamestart McCarren\surnameend},
  \bibinfo{author}{Jan \surnamestart Moraal\surnameend}, \bibinfo{author}{Diego
  \surnamestart Rivera~Garrido\surnameend}, \bibinfo{author}{David
  \surnamestart Tuin\surnameend}, \bibinfo{author}{Malcolm \surnamestart
  Vassallo\surnameend}, \bibinfo{author}{Pieter \surnamestart Wils\surnameend}
  \& \bibinfo{author}{Jim \surnamestart Portegies\surnameend}
  (\bibinfo{year}{2024}): \emph{\bibinfo{title}{Waterproof: Educational
  Software for Learning How to Write Mathematical Proofs}}.
\newblock In \bibinfo{editor}{Julien \surnamestart Narboux\surnameend},
  \bibinfo{editor}{Walther \surnamestart Neuper\surnameend} \&
  \bibinfo{editor}{Pedro \surnamestart Quaresma\surnameend}, editors: {\slshape
  \bibinfo{booktitle}{Proceedings 12th International Workshop on Theorem
  proving components for Educational software. (ThEdu'23)}}, {\slshape
  \bibinfo{series}{Electronic Proceedings in Theoretical Computer Science
  (EPTCS)}} \bibinfo{volume}{400}, \bibinfo{publisher}{Open Publishing
  Association}, pp. \bibinfo{pages}{96–--119}, \doi{10.4204/EPTCS.400.7}.

\bibitemdeclare{article}{wemmenhove2025servicedesign}
\bibitem{wemmenhove2025servicedesign}
\bibinfo{author}{Jelle \surnamestart Wemmenhove\surnameend},
  \bibinfo{author}{Dorina \surnamestart Bór\surnameend},
  \bibinfo{author}{Rianne \surnamestart Conijn\surnameend} \&
  \bibinfo{author}{Jim \surnamestart Portegies\surnameend}
  (\bibinfo{year}{2025}): \emph{\bibinfo{title}{Service Design for the
  Improvement of Intelligent Tutoring Systems: A Case Study}}.
\newblock {\slshape \bibinfo{journal}{Journal of Computer Assisted Learning}}
  \bibinfo{volume}{41}(\bibinfo{number}{4}), p. \bibinfo{pages}{e70088},
  \doi{10.1111/jcal.70088}.
\newblock \bibinfo{note}{E70088 JCAL-24-1207.R1}.

\bibitemdeclare{article}{zandieh2014issuesconditional}
\bibitem{zandieh2014issuesconditional}
\bibinfo{author}{Michelle \surnamestart Zandieh\surnameend},
  \bibinfo{author}{Kyeong~Hah \surnamestart Roh\surnameend} \&
  \bibinfo{author}{Jessica \surnamestart Knapp\surnameend}
  (\bibinfo{year}{2014}): \emph{\bibinfo{title}{Conceptual blending: Student
  reasoning when proving ``conditional implies conditional'' statements}}.
\newblock {\slshape \bibinfo{journal}{The Journal of Mathematical Behavior}}
  \bibinfo{volume}{33}, pp. \bibinfo{pages}{209--229},
  \doi{10.1016/j.jmathb.2013.11.007}.

\bibitemdeclare{article}{zazkis2015proofscore}
\bibitem{zazkis2015proofscore}
\bibinfo{author}{Dov \surnamestart Zazkis\surnameend}, \bibinfo{author}{Keith
  \surnamestart Weber\surnameend} \& \bibinfo{author}{Juan~Pablo \surnamestart
  Mejía-Ramos\surnameend} (\bibinfo{year}{2015}): \emph{\bibinfo{title}{Two
  proving strategies of highly successful mathematics majors}}.
\newblock {\slshape \bibinfo{journal}{The Journal of Mathematical Behavior}}
  \bibinfo{volume}{39}, pp. \bibinfo{pages}{11--27},
  \doi{10.1016/j.jmathb.2015.04.003}.

\end{thebibliography}
\end{document}